# How Much Do You Earn as a Stock Trader?

*Investment Performance, Trading Costs, and the Implicit Wage of Individual Investors*

Honggao Cao

## Abstract

People who trade their own stocks supply both the capital and the labor. How much do they earn for the work? We compare what an investor ends up with after expenses with what she would have had by leaving her investments alone. Dividing the difference by the additional hours spent on trading gives her implicit hourly wage.

Published studies using brokerage records can compare investment outcomes, but the records do not show how many hours investors worked. We use simulations to examine what those hours might pay under different assumptions about forecasting ability, trading costs, and trading frequency. In a five-year simulation of 10,000 investors with modest forecasting ability and a round-trip trading cost of 0.05%, about two-thirds of daily traders whose accounts grew would have ended up with more by leaving their investments alone. The median shortfall relative to holding was 75 cents per hour of work. With trading costs set to zero from the outset, the median gain over holding was six cents per hour. Waiting for stronger forecasts brought the average result close to what investors would have earned by holding, while leaving the hours spent looking for opportunities unchanged. We consider how AI might change that work and why an investor might willingly pay for the chance of an extraordinary gain.

## 1. The work of a stock trader

Suppose you made $5,000 in the stock market last year. You spent about 500 hours studying companies, following developments that might affect their businesses, and deciding which stocks to buy or sell. How much did you earn per hour?

Ten dollars would seem to be a reasonable answer. But suppose you had been unusually busy with your regular job and had spent none of those 500 hours trading. You would still have owned the stocks you held at the beginning of the year. What would they have been worth at the end of the year?

Imagine that your brokerage firm added one line to your annual statement showing that amount. You began the year with $100,000. Your account now contains $105,000. The additional line shows $110,000. Your investments gained $5,000, but trading left you $5,000 behind. As a trader, you paid $10 an hour for the work you did.

Now suppose your account had declined to $95,000 and the additional line showed $90,000. You might have been considerably less pleased with your investment experience. Yet the same 500 hours of work earned you $10 an hour.

A professional trader employed by a financial institution can tell us how much the institution paid her last year. An individual trading her own savings receives the returns to her capital and the compensation for her work in the same account. She can follow the value of that account throughout the day and still have little idea how much she earns for her work.

The distinction occurred to us while considering why people devote so much time to trading stocks. Trading must be a “profitable” strategy. Otherwise, why bother with the extra anxiety?

What constitutes a profit depends in part on what the trader would have done with her money and her time. We begin with the money: what does trading add to the account that the investment would not have earned on its own? Once we have an answer, we can ask whether it warrants the work and what else the trader may value about the experience.

## 2. Separating investment returns from compensation for work

Consider an investor who owns shares of a fund that tracks the S&P 500. She occasionally sells the shares when she anticipates a market decline and buys them back when she considers it advisable to do so. Had she decided at the beginning of the year to discontinue this activity, she would have kept the fund. We can therefore reconstruct the account she would have had without making those decisions.

We give both accounts the same initial investment and make the same deposits and withdrawals on the same dates. We include dividends and earnings on uninvested cash. We also account for the expenses of each course of action. If the trader pays for research out of a separate checking account, that payment can escape our attention just as easily as the time she spends reading it.

Let A be the actual ending balance and B the ending balance under the alternative, both in dollars after expenses. Let H be the additional hours devoted to trading over the same period. For H greater than zero, the implicit wage w, in dollars per hour, is

$$w = \frac{A - B}{H}$$

The hours include more than the time it takes to place an order. An afternoon spent investigating a company belongs in H even if the investor decides the following morning to leave her investments alone. Deciding that an opportunity is unpromising can be among the more valuable uses of a trader’s time. The wage measures the financial result per additional hour; the trader can then judge whether it was worth giving up that time.

We can also ask how well the trader would have to do to earn a particular wage. Table 1 uses the reported returns of SPY, an exchange-traded fund tracking the S&P 500, for three periods ending November 30, 2026 [1]. In each case we begin with $100,000, reinvest distributions and assume no subsequent deposits or withdrawals.

**Table 1. Ending balance needed to earn $30 per hour from trading**

| Time invested | Fund return | Left alone | Hours worked | Balance for $30/hr |
| --- | ---: | ---: | ---: | ---: |
| One month | −3.01% | $96,990 | 40 | $98,190 |
| One year | 8.35% | $108,350 | 500 | $123,350 |
| Five years | 11.40% a year | ≈ $171,564 | 2,500 | ≈ $246,564 |

The balances and hourly earnings are before personal taxes. We use fund returns at net asset value and compound the rounded five-year annual rate. Hours are illustrative. The last column adds $30 per hour worked to the balance from holding the fund.

Suppose a trader doubled her initial $100,000 over five years and worked the 2,500 hours shown in Table 1. She could justifiably be pleased. But about $71,564 of her $100,000 gain would have been available to her without

the work. The remaining $28,436 would have paid her approximately $11.37 an hour. Would she have accepted a second job at that wage?

An investor who trades individual stocks may reasonably object that she would never have held SPY. We need to ask her what she would have held. The stocks she already owned may provide a better comparison. If she needed some of the money for a down payment, keeping part of it in cash might have been appropriate. We would want to establish the alternative before learning which investment performed best.

The purpose of a transaction matters as well. Suppose she borrows 100 shares, sells them at $100 a share, and later buys them back at $150. The short sale costs her $5,000 before borrowing charges and any dividends she owes the lender [2]. If she was betting on a price decline, the loss tells her what that bet cost. If she was protecting a larger investment, she was also paying for protection against an unfavorable outcome. We would then compare the portfolio with what she could have held with comparable protection, rather than judge the hedge by the loss on the short sale alone.

Even a well-chosen comparison gives us a realized wage for a particular period. A trader who assumed more risk may have benefited from a favorable year. A fortunate choice can also pay well. How much the work earned and how much of that outcome we can attribute to skill are related questions that require different evidence.

## 3. How much do traders earn?

How close can we come to adding the second line to actual brokerage statements? A study of 66,465 households holding common stocks at a U.S. discount brokerage from 1991 through 1996 compared their performance with what each household would have earned by retaining its holdings at the beginning of the year. On average, the households could have improved their annual returns by about two percentage points by keeping those holdings [3].

A comparison with a broad market index in the same study gives some indication of the importance of expenses. Before transaction costs, 49.3% of households outperformed the index. After costs, 43.4% did. The records allow us to reconstruct investment outcomes in that period. They leave us wondering how many evenings the households spent obtaining them.

Suppose we knew. We could calculate what each household earned per hour by trading. We would still have difficulty determining how much of the result came from the household’s ability to select stocks and how much from good or bad luck.

In a simulation we can give 10,000 traders the same modest forecasting ability and the same hours of work. How differently would they fare? At first, they act on every forecast. This lets us see what repeated trading costs when some forecasts are too weak to cover the expense. In Section 4 we let the same traders wait.

In the brokerage study, leaving the investments alone meant retaining the stocks each household held at the beginning of the year. In our simulation, each trader starts with half her savings in a broad stock fund and half in cash. Leaving those investments alone means keeping the fund shares and leaving the cash untouched. The holdings differ, but the question is the same: what did trading add to what the investor would otherwise have had?

Starting balances vary with the distribution described in Section 7 and Appendix A. A trader who acts on a forecast puts half her available cash into the trade and keeps her fund shares. The fund produces the same dollar gain or loss in both accounts. Only the use of cash differs.

Each morning she forecasts a stock’s return after allowing for its exposure to the market. She takes a position that gains if this market-adjusted return has the sign she predicts. She closes it that evening. The round trip costs five cents per $100. She works two hours a day for 240 trading days, or 480 hours a year (Appendix A).

**Table 2. Did trading help the investors whose accounts grew over five years?**

| Actual account | Beat holding | Trailed holding | Total |
| --- | ---: | ---: | ---: |
| Grew | 1,932 (32.9%) | 3,947 (67.1%) | 5,879 (100%) |
| Shrank | 273 (6.6%) | 3,848 (93.4%) | 4,121 (100%) |
| Total | 2,205 (22.05%) | 7,795 (77.95%) | 10,000 (100%) |

Percentages are calculated within each row. Of the 5,879 accounts that grew, for example, 32.9% beat holding.

About two-thirds of the investors who made money would have made more by leaving their investments alone. Conversely, 273 investors who lost money would have lost even more had they done nothing. In this simulation, whether the account grew tells us less about the pay for trading than whether it beat the alternative.

Would the work have looked as costly after only a month? Table 3 follows the accounts from the end of the first month. In the simulation, the fund has a positive expected return, and more accounts show a gain as the period lengthens. But the fund also grows in the comparison accounts. The expense of repeatedly acting on weak forecasts makes it harder to beat those accounts.

**Table 3. Investment gains and compensation for trading over three periods**

| Holding period | Account grew | Beat holding | Median pay/hr | At least $30/hr |
| --- | ---: | ---: | ---: | ---: |
| One month | 50.8% | 46.4% | −$0.39 | 12.60% |
| One year | 52.9% | 35.7% | −$0.44 | 0.90% |
| Five years | 58.8% | 22.1% | −$0.75 | 0.01% |

Median pay is the middle value of the traders’ hourly earnings over 40, 480 and 2,400 hours, respectively. The last column gives the share earning at least $30 per hour. Only one trader did so over five years. Of the 2,205 who beat holding over five years, 63 (0.63% of all traders) beat it in every year.

One good trade could cover much of the $1,200 needed to earn $30 an hour in the first month. To maintain that wage for five years, the trader would have to finish $72,000 ahead. A lucky first month can look very much like a promising career.

Over five years the accounts gained $58.54 million, or $5,854 per account. Left alone, they would have gained $107.40 million, or $10,740 per account. On average, the trades added $2,112 before $6,998 in expenses, leaving a shortfall of $4,886 per account, or $48.86 million in all. The average shortfall is about $2.04 per hour over 2,400 hours; the median trader lost $0.75 per hour. The two figures answer different questions: the mean spreads the total loss across accounts, while the median describes the account in the middle. The simulated traders did not trade with one another.

How much of the shortfall could the trader avoid if execution were free? On the positions she actually took, the median hourly result across traders was five cents before expenses and a loss of 75 cents afterward. That comparison leaves the original positions unchanged. But a trader who kept the money she would have spent on a trade could have put some of it to work the next morning.

We therefore repeated the experiment with free trading from the first day. Each trader could now use the money she saved to take larger positions. Over five years, 53.9% beat holding. Median earnings were six cents an hour. Of the 10,000 traders, 25 earned at least $30 an hour.

What would we make of a trader who beat holding five years in a row? Each year, about 36% of our traders beat holding. If the outcomes were independent from year to year, how many would we expect to win five years in succession? Multiplying the five annual win rates together and applying the result to 10,000 traders gives us about 63. We found 63.

Had we interviewed these 63 traders, we might have learned a good deal about their methods. We already know something an interviewer might have had considerable difficulty establishing. None had greater forecasting ability than the others.

Actual traders can differ in skill. They may also improve their methods, trade less often, or stop. A study of Taiwanese day traders from 1992 through 2006 identified a small group who reliably earned positive abnormal returns after fees. They accounted for fewer than 1% of the day traders studied [4]. The ability to identify such traders in advance is of considerable interest to anyone contemplating trading for a living.

## 4. The economic value of predictive ability

Our traders have acted on every forecast. Yet a forecast can point in the right direction on average and still be too weak to justify the expense. How strong would a forecast have to be for a trade to pay for itself in expectation?

Suppose a trader notices that a company’s unpaid invoices are growing much faster than its sales. She examines the company’s accounts, the experience of its competitors and other information available that morning. Her model combines these observations into a score. A high positive score suggests that the stock is undervalued. A large negative score suggests that it is overvalued.

How much confidence should she place in the score? We can collect her forecasts over many days, including the days on which she did nothing, and compare them with the market-adjusted returns that followed. We call the correlation between the two the information coefficient (IC).

For the simulation, we set the correlation between a trader’s scores and subsequent market-adjusted returns at 0.01. A study of book-to-market ratios and subsequent returns across stocks reported an IC of this magnitude for 1988–1992 [5]. That result gives us a point of comparison for the size of the number. It is a correlation across stocks, while ours is an assumed correlation over time for one trader.

Suppose our trader calculated an IC of 0.01 from her own record. Could she conclude that she had some ability to predict returns? With a short record, a correlation that small could easily arise by chance. Conversely, a trader with a small but genuine advantage may have difficulty detecting it in her record [6]. In our experiment we know she has that advantage because we gave it to her. What is it worth?

Suppose this morning’s score is one standard deviation below its average. In the model, daily market-adjusted returns have a standard deviation of 2%. With an IC of 0.01, a score one standard deviation below average implies an expected market-adjusted return of −0.02% (Appendix A). Shorting $10,000 therefore gives an expected gain of $2 before expenses. At five cents per $100, opening and closing the position costs $5. The forecast contains useful information, but acting on it costs $3 in expectation.

Would she still pay $5 if her broker charged no commission? She might. A trader who buys at the asking price and sells at the bid pays the difference even if the quotes never change. In one experiment, average round-trip costs across brokerage accounts ranged from 0.07% to 0.46% before commissions [7]. We use 0.05% as a low-cost illustration. The actual cost depends on the stock and how the order is filled. At 0.02%, the $2 gain would just cover her costs.

At our assumed cost of $5, a score three standard deviations below average gives her an expected gain of $6 before expenses and $1 afterward. She can therefore improve her prospects by waiting until the score is more than 2.5 standard deviations from its average in either direction.

Portfolio managers face a similar choice. Limiting turnover can improve risk-adjusted performance once trading costs enter the calculation [8]. We gave our traders the same forecasts and returns and allowed them to wait. They had one considerable advantage. They knew their true forecasting ability, the volatility of returns and the cost of a trade. A trader who overestimates her ability will accept weaker forecasts than she can afford to act on.

**Table 4. What does the trader gain by waiting?**

| Five-year results | Act daily | Wait for a strong score |
| --- | ---: | ---: |
| Trades per year | 240 | About 3 |
| Monitoring hours per year | 480 | 480 |
| Mean gain over holding | −9.42% | +0.02% |
| Share beating holding | 22.05% | 49.12% |

The mean gain is the average difference in ending wealth divided by each account’s initial wealth, expressed as a cumulative percentage over five years. Appendix B examines the sensitivity of the results to costs and predictive ability.

Could a trader gain by acting only once or twice in a year? Yes. If only two forecasts cleared the threshold, both trades would have a positive expected gain after costs. She could still lose money on both. In another year she might have no reason to trade at all. The rule tells her how strong a forecast must be. The number of trades follows from the forecasts she receives.

In our experiment, waiting nearly eliminated the average shortfall. The estimated five-year advantage of 0.02% is too small to distinguish reliably from zero (Appendix B). Our traders made about three trades a year on average. Each still spent 480 hours a year looking for those opportunities.

Return for a moment to our $10,000 example. Suppose the trader found three opportunities in a year, each offering an expected gain of $1 after expenses. Each trade would be worth making once she had found it. Was it worth spending 480 hours to find all three for an expected gain of $3? Could AI take over some of that work?

## 5. Trading in the age of artificial intelligence

An AI assistant could examine the reports overnight and alert the trader on the few mornings when the forecast met her threshold. It could save her time without improving a single forecast. To see what time savings alone mean for the hourly wage, consider the daily strategy again and leave its trades unchanged.

Suppose the assistant reduces two hours of daily work to 24 minutes without changing a single decision or charging a fee. In the first year of daily trading, the median shortfall is about $213. Spread over 480 hours, it is a loss of $0.44 per hour. Spread over 96 hours, it is a loss of $2.22 per hour. The larger hourly loss does not mean the assistant made her worse off: her account is worth exactly the same, and she has 384 hours back.

What would she do with those hours? She might spend the evenings with her family. She might also use them to investigate another hundred stocks. Her experience could lead her to reconsider the activity itself. A recent working paper linking investors’ conversations with an AI assistant to their transaction records found that those who adopted the assistant shifted their investments toward index funds relative to individual stocks [9]. We would be interested in knowing how the time they devoted to managing their investments changed as well.

An assistant might also discover something about a company that the trader had overlooked. Return to the company whose customers have been slow to pay. Suppose thousands of investors now have assistants that draw their attention to the same development before the market opens. At what price will our trader be able to sell the stock?

To anticipate a deterioration in the company’s business, she needs to understand what the unpaid invoices imply for its future earnings. To profit from that understanding, she also needs to know how much of the anticipated deterioration the price already reflects. As more investors acquire the first capability, the second question becomes particularly important.

## 6. What do traders collectively accomplish?

Our trader’s decision to sell raises a question we could set aside in the individual simulation: who buys? There, an outside party was always available at the quoted price. To see what traders as a group can earn from one another, first suppose they trade only among themselves. We can then ask a different question: how might their orders change the prices at which they trade?

Suppose we sell you 100 shares at $100 a share. A week later we buy them back from you at $110. You have made $1,000. We have our original shares and $1,000 less than we would have had if we had kept them. If we needed the money for a week, we might nevertheless be glad that you were willing to buy.

Extend this calculation to a group that trades a fixed supply of shares only among its own members. In this example, the group ends with the same shares at the same valuation as under holding. Payments for shares pass from one member to another. The group’s gains and losses from trading therefore cancel before outside expenses. The shares themselves could have doubled in value; the group would have enjoyed that appreciation either way [10].

The reverse is also possible. By October 6, 2026, an investment of $100,000 tracking the price of the S&P 500 since the preceding year-end would have appreciated by about $14,220. By December 15 the gain had fallen to $701, excluding dividends [11]. Who received the $13,519 that disappeared from the investor’s statement?

Nobody had to receive it. The same investor could have held the shares throughout the decline. We can account for the $1,000 you made in our transaction by examining what happened to our money. We cannot account for a change in the market valuation of all outstanding shares in the same way.

The accounting leaves open what traders do to prices along the way. Someone who buys when a price has fallen below a reasonable assessment of business value can moderate a decline. Many traders acting on the same mistaken assessment can deepen it. That is a question about how orders move prices, rather than how traders divide gains at given prices.

Suppose forty traders are following the same company. A dealer quotes a price, then adjusts it upward if the traders collectively want a net long position and downward if they want a net short position. What happens to the price when half the traders acquire a better forecasting tool?

We kept the fortunes of the company the same and varied what the traders knew about them. With the original forecasts, annualized price volatility averaged 16.32%. When the twenty traders received better forecasts and made independent errors, volatility fell slightly to 16.27%. When their forecasts were just as accurate individually but their errors were highly correlated, volatility rose to 16.58%.

An error that leads one trader to buy may be offset by another’s decision to sell. When many make the same error, their orders tend to push the price in the same direction. In all three cases, prices grew at nearly the same rate. We gave the business the same path and limited how far orders could move the price from the dealer’s initial quote. Appendix C explains why those choices matter. The experiment cannot tell us how much traders contributed to the fluctuations of the S&P 500.

Even when one trader’s gain is another’s loss, someone who needs to sell, protect a holding, or learn from a market price can benefit from the presence of other traders. Those services are different from the financial return we have been measuring. For the person who hopes to earn a living by trading, one question still remains: even if she can beat her alternative, how much would that pay with the money she has?

## 7. Investment capital and the pursuit of extraordinary returns

Suppose four traders each work 500 hours a year. How much does each earn if she beats her alternative by five percentage points after expenses? What if she does four times as well?

**Table 5. How starting capital and investment performance affect hourly pay**

| Starting capital | Extra at 5 pp | Pay/hr at 5 pp | Extra at 20 pp | Pay/hr at 20 pp |
| --- | ---: | ---: | ---: | ---: |
| $5,000 | $250 | $0.50 | $1,000 | $2.00 |
| $25,000 | $1,250 | $2.50 | $5,000 | $10.00 |
| $100,000 | $5,000 | $10.00 | $20,000 | $40.00 |
| $500,000 | $25,000 | $50.00 | $100,000 | $200.00 |

The two examples assume annual returns 5 or 20 percentage points (pp) above the alternative after expenses. We divide the extra earnings by 500 hours.

With $5,000, even a twenty-percentage-point advantage earns the trader only $2 an hour. How many people trade with so little money?

A FINRA regulatory filing reports information from seven U.S. brokerage firms on the balances and day trading activity of the firms’ customers for a five-day period in January 2025 [12]. Among cash accounts with at least four day trades during that week, more than half held $5,000 or less. The distribution was quite different for margin accounts, in which the customer can borrow.

**Table 6. Equity in accounts with at least four day trades, January 13–17, 2025**

| Account equity | Cash accounts | Margin accounts | Combined |
| --- | ---: | ---: | ---: |
| Up to $5,000 | 51.2% | 5.3% | 27.6% |
| Over $5,000 to $20,000 | 15.2% | 2.7% | 8.8% |
| Over $20,000 to $25,000 | 2.2% | 1.3% | 1.7% |
| Over $25,000 to $30,000 | 1.9% | 11.2% | 6.7% |
| Over $30,000 to $50,000 | 4.5% | 19.7% | 12.3% |
| Over $50,000 | 24.9% | 59.8% | 42.8% |

We calculated the percentages using the average numbers of accounts reported across seven brokerage firms in Table 2 of [12]. For the combined column, we added the numbers of cash and margin accounts in each equity range before calculating the percentages. The $25,000 minimum equity requirement then applicable to pattern day traders in margin accounts may help explain why relatively few of those accounts held less than $25,000. Percentages may not add to 100% because of rounding.

Under the assumptions of Table 5, more than half of the cash accounts in Table 6 would have earned at most $2 an hour even with a twenty-percentage-point advantage. One person may have several accounts. The $5,000 in one account might be all of someone’s savings or a small sum set aside for speculation.

Table 6 tells us that 42.8% of all the accounts held more than $50,000. How much more? We assigned each of these accounts $100,000 in the simulation. Using $75,000 or $150,000 instead changes the average five-year shortfall from $4,886 to $3,879 or $6,900, respectively. In all three cases the same 22.05% beat holding. The amount invested changes what a correct decision pays and what a mistake costs (Appendix B).

But consider what we have been asking the person with $5,000. We have wondered whether she would be willing to work 500 hours for an additional $250. How likely is it that she undertook the work with that prospect in mind?

Suppose she has devoted her evenings to studying a small company because she thinks its stock might increase tenfold. The possibility that interests her is what she could do with $50,000. She may have thought about that question considerably more than she has thought about her hourly wage.

## 8. The price of hope

People sometimes give lottery tickets as gifts. Suppose a friend slips a $10 ticket into your birthday card. Before you have had a chance to thank her, she wants to know what you will do with the money.

“How much did we win?”

“Nothing yet. The drawing is Saturday.”

By the time dinner is over, you have paid off the mortgage, quit your job and taken your friend on a trip. Had she put a ten-dollar bill in the card, you could have bought exactly the same ticket. We doubt you would have had the same conversation.

Suppose she calls on Sunday to say she is sorry you got nothing for your birthday. Would you agree?

Part of the pleasure of owning a lottery ticket may have been enjoyed before the drawing. In an experiment in which lottery participants could choose when to learn the outcome, many preferred to wait. The anticipation itself contributed to their experience [13].

The following week another $10 can buy another period of anticipation. Someone who buys a stock hoping for an extraordinary gain can entertain that possibility for years. The investment that gives her something to look forward to in the morning may also be what keeps her awake at night.

There is an important difference. Nobody at dinner believes that an additional evening of research will improve the chances of winning on Saturday. The stock trader has reason to wonder whether another evening of work might make a difference. Sometimes it will.

Some individual investors favor stocks offering a small chance of unusually large gains [14]. Our simulation, with its succession of small daily opportunities, leaves out much of what might attract someone to such a stock. It measures what trading adds to her account. The birthday gift gives us a reason to ask what she might be willing to pay for the experience itself.

Two people might buy the same stock for quite different reasons. One may overestimate how much she knows about the company. Overconfidence alone can lead investors to trade more often [15]. The other may have a fair idea of how little she knows and still enjoy having a chance at a large gain. What could we learn from their brokerage statements about that difference?

We would like to follow individual traders for a month, a year and five years, including those who decide to stop. At the outset, we would ask each trader what she would do with her money if she discontinued trading. Before showing her the two balances, we would ask how much she thought her work had earned, how much time she devoted to it and how often a position interrupted her sleep.

Suppose she finds that she has spent 500 hours to end up $5,000 behind. Would she willingly undertake the work again? We began with the assumption that trading must be profitable to justify the additional anxiety. If she says yes, we would like to know what made the experience worth $5,000 and 500 hours of her time.

Your friend knew how much she paid for the pleasure of imagining what you might do with your winnings. A stock trader may spend years purchasing the possibility of becoming wealthy without ever seeing the bill.

We would like to see one additional line on the brokerage statement.

*What your investments would have been worth had you left them alone.*

What you choose to do with that information is another matter.

## AI-Use Disclosure

AI tools were used in the development of this working paper for intellectual exploration, literature discovery, engineering assistance, drafting, and editorial review. The author developed and directed the research, formulated its central propositions, reviewed the engineering observations and resulting arguments, and takes responsibility for the final content.

## Appendix A. How the two accounts are constructed

The purpose of this appendix is to make the comparisons in Sections 3 and 4 reproducible. We follow each pair of accounts through the same investment opportunities. The holdings of the fund and the fund’s returns are identical within each pair. Only the use of cash differs.

We draw starting balances in proportion to the combined account counts behind Table 6. We use the midpoints of the first five intervals ($2,500, $12,500, $22,500, $27,500 and $40,000) and assume $100,000 for the open upper interval. Table B2 varies that assumption.

Half of each account purchases a fund. For f decisions per year, its independent normal log returns per period have mean $(0.07 - 0.18^2/2)/f$ and standard deviation $0.18/\sqrt{f}$. The remaining half begins in cash earning no interest. Each active position uses half the current trading cash, which absorbs the gains, losses and costs. The baseline uses $f = 240$. We also consider 48 and 12 decisions per year.

The two halves serve different roles. The initial split leaves part of the account invested in the fund and part available for trading. For a given path of returns and forecasts, changing the starting cash balance scales the dollar gains and losses from trading under the proportional sizing and cost assumptions. Changing the share of cash used in each trade is a different choice: it changes the size of each gain or loss and thus the cash available for the next trade. The half-cash rule is an illustrative sizing assumption.

We model the trading position as if the trader had hedged its exposure to the market. She earns the stock’s market-adjusted return on a long position and its negative on a short position. We leave out the practical difficulties and any separate cost of establishing and maintaining the hedge.

To give forecasts limited predictive power, let $S$ be a standardized score and $E$ an independent standard normal error. Both have mean zero and variance one. With $\rho$ denoting the assumed IC and $\sigma$ the standard deviation of the market-adjusted return per period, the return $R$ is

$$R = \sigma[\rho S + \sqrt{1 - \rho^2}\, E].$$

The code draws the return first and then the score conditional on that return. This gives the same joint normal distribution. The trader sees only the score before deciding. We set $\sigma = 0.02\sqrt{240/f}$. The daily value is 0.02. Holding the per-period IC fixed when changing the decision interval lets us compare schedules at equal assumed correlation. Actual forecasting ability may vary with the horizon.

Buying on a positive score and selling short on a negative one produces an expected gross return of $\sigma\rho|S|$ per dollar of the position, conditional on the score. For a round-trip cost $c$ per dollar and positive $\rho$, the expected gain after cost is positive when the magnitude of the score exceeds the threshold $s^*$ given by

$$s^* = \frac{c}{\sigma\rho}$$

Here $s^*$ is the break-even score magnitude. We trade only if $|S|$ exceeds $s^*$. For $c = 0.0005$ and $\rho = 0.01$, the threshold is 2.5. A standard normal score exceeds 2.5 in magnitude about 1.24% of the time, or 2.98 times in 240 decisions. The trader must know the strength of the relationship and the applicable costs to use this rule.

The individual experiment omits taxes, margin calls and separate borrowing fees. The assumed round-trip rate covers execution costs. Positions settle each period. The model does not reproduce large jumps in individual stocks or the behavior of traders learning to change their methods.

## Appendix B. Forecasting ability, trading costs and account size

Sections 3 and 4 raise two questions. How much of the shortfall arises from the cost of acting on forecasts, and how much better would the forecasts have to be for most traders to benefit? Table B1 varies one assumption at a time, keeping daily participation and 480 hours of work in the first year.

**Table B1. First-year results from acting on every daily forecast**

| Average IC | Cost per $100 | Beat holding | Median hourly wage |
| --- | ---: | ---: | ---: |
| 0.01 | $0.00 | 52.1% | $0.05 |
| 0.01 | $0.02 | 45.1% | −$0.14 |
| 0.01 | $0.05 | 35.7% | −$0.44 |
| 0.01 | $0.10 | 23.1% | −$1.55 |
| 0.03 | $0.05 | 46.0% | −$0.12 |
| 0.05 | $0.05 | 56.1% | $0.19 |
| 0.10 | $0.05 | 78.1% | $1.81 |

The cost covers both entering and leaving the position. The last column takes the median of individual dollar differences divided by hours. A tie does not count as a win.

Even with an IC of 0.05 and the original trading cost, only 2.7% earned $30 an hour or more in the first year. For the five-year comparison in Section 3, we first divide each trader’s gross gains on the original positions by 2,400 hours. In the separate cost-free run, we set costs to zero before sizing any positions. The median hourly figures are $0.053 and $0.061, respectively.

The selective rule in Table 4 produced an average five-year difference of 0.0236 percentage points of initial wealth, with a simulation standard error of 0.0196 points. The model gives qualifying trades a small positive expected gain. This run estimates its magnitude imprecisely. Neither this calculation nor the sensitivity checks measure uncertainty about the assumptions themselves.

How much does the assumed balance of the largest accounts matter? We changed only the starting amount for the 4,269 simulated accounts in the open upper interval. Each account faced the same forecasts and returns in all three runs.

**Table B2. Five years of daily trading under three assumptions about large accounts**

| Balance assigned above $50,000 | $75,000 | $100,000 | $150,000 |
| --- | ---: | ---: | ---: |
| Mean shortfall per account | $3,879 | $4,886 | $6,900 |
| Median hourly earnings | −$0.69 | −$0.75 | −$0.79 |
| Mean gain over holding | −9.42% | −9.42% | −9.42% |
| Share beating holding | 22.05% | 22.05% | 22.05% |
| Earning at least $30/hr | 0.00% | 0.01% | 0.11% |

The mean gain uses each account’s starting balance as the denominator. In this simulation, proportional costs and position sizes mean that doubling an account’s balance doubles its dollar difference and hourly earnings, without changing whether it beats holding. The last row represents 0, 1 and 11 traders, respectively.

In a separate check on the accounting in Section 6, we pair traders who receive forecasts about the same opportunity. When the forecasts have opposite signs, the pair trades half the smaller cash balance. We vary the correlation of the forecast errors from zero to one. Gross gains cancel within each pair. Appendix C asks what happens when the traders’ decisions also affect the price.

## Appendix C. When traders see the same opportunity

Section 6 asks whether giving traders better information can make prices more volatile. To isolate the effect of sharing errors, we give the same twenty traders equally accurate forecasts in two markets. In one market their errors are independent. In the other they tend to be wrong together.

We simulate 128 independent markets, each with forty traders and 1,200 trading days. We repeat each market under the three conditions in Table C1, reusing the same random draws. Business value starts at 100. Each day its logarithm changes by 0.05/240 plus 0.01 times a standard normal shock. The dealer’s initial log quote equals log business value plus 0.003 times an independent standard normal error.

Each trader receives a standardized signal about the next day’s shock to business value. Here the information coefficient measures the correlation with that shock. In Appendix A the target was the market-adjusted return on a trade. The distinction matters because orders can move the price before the trader can earn a return.

For a correlation r, we form the signal by multiplying the next shock by r and adding a standard normal forecast error multiplied by $\sqrt{1 - r^2}$. Traders observe the signal before the shock occurs. Initially r is 0.01 for everyone. We then raise it to 0.03 for half the traders. In the shared-error case, each of the twenty receives an error equal to $\sqrt{0.80}$ times a common draw plus $\sqrt{0.20}$ times a private draw. These independent standard normal draws give their errors a correlation of 0.80. We draw fresh errors each day.

Four groups of ten traders use the signals differently. One uses the signal alone. A second can observe the standardized quote error and subtracts 0.85 times that error from the signal. Two groups respond to the previous log price change divided by 0.01. One adds 0.65 times this quantity and the other subtracts 0.45 times it. The first day’s prior change is zero. Five traders in each group receive the improved signal.

For a final score s, the trader wants to hold 100 tanh(s) shares, limiting each position to 100 shares in either direction. The dealer takes the opposite side and adds 0.006 times the average desired holding divided by 100 to the initial log quote. This adjustment stays between −0.006 and 0.006. It can change sharply from one day to the next, but only its ending and starting values enter the cumulative log price change.

**Table C1. Annualized price growth and volatility in the same 128 markets**

| Forecasts | Growth | Volatility |
| --- | ---: | ---: |
| Original forecasts | 4.34% | 16.32% |
| Better forecasts, independent errors | 4.34% | 16.27% |
| Better forecasts, shared errors | 4.33% | 16.58% |

We use 1,199 daily log price changes per market, excluding final settlement. Growth is 240 times the mean daily change. Volatility is the standard deviation of daily changes times $\sqrt{240}$. We average each measure across markets.

Sharing errors raised volatility by 0.31 percentage points relative to equally accurate forecasts with independent errors. The standard error of the paired difference across markets was 0.009 percentage points. It measures simulation uncertainty under these assumptions.